%% file: arxiv.tex
\documentclass{fairmeta}
\usepackage{tikz}
\usetikzlibrary{arrows.meta,calc,fit,positioning}
\usepackage{stfloats}

\usepackage{amsmath,amssymb,mathtools}
\usepackage{xcolor}

\title{\texorpdfstring{$N$}{N}-best Verifier for Semantic-ID Generative Retrieval}
\input{arxiv_metadata}
\hypersetup{
  pdftitle={N-best Verifier for Semantic-ID Generative Retrieval},
  pdfsubject={Research preprint draft},
  pdfkeywords={Generative Retrieval, Post-Training, Learning to Rank}
}

\abstract{
Semantic-ID (SID) generative retrieval is trained by teacher-forced
next-token prediction (NTP), yet serving returns ranked items after finite
beam search and SID-to-item grounding, often with several relevant items per
history.  NTP therefore does not generally optimize the multi-positive
item-ranking objective that serving ultimately requires.  For a fixed candidate pool, the two objectives are equal only when there is only one positive candidate and each 
SID  corresponds to exactly one candidate item---conditions broken by SID collisions and invalid or
unretrieved routes.
This paper presents the \emph{$N$-best Verifier} (NBV), a parameter-efficient,
serving-aligned post-training method.  A frozen generator produces its implemented
$N$-best item pool; NBV then uses frozen history states, candidate SID
embeddings, and sequence scores to increase the aggregate probability assigned
to relevant in-pool items over the generator's own distractors.  In the
OpenOneRec experiments, only a 3.23--4.82M-parameter ranker---0.06--0.19\%
of the corresponding generator---is trained; generation, search, and grounding
remain fixed.
Across four released OpenOneRec backbones, NBV improves Short Video Rec
Recall@32 by 13.7--14.6\% and Pass@32 by 14.2--16.2\% over likelihood ranking
on the identical pool, and substantially improves Ads Rec.  A parameter-matched
DIN adaptation retains most of these gains but trails NBV on 14 of 16
task--backbone--metric comparisons.  This matched control isolates scoring
architecture while holding frozen generator representations, pool-matched
supervision, and parameter count fixed.  Controlled analysis attributes the opposite
Beam-32-to-Beam-512 NLL changes across tasks to SID-to-item grounding: full-posting
expansion barely changes Short Video Rec but crowds the Ads Rec top ranks,
while NBV recovers useful candidates exposed by wider search.  Ablations show
that both multi-positive supervision and generated hard negatives matter;
the tested MIR-style SID-only ranker remains below frozen likelihood ranking.  On
YaMBDa-5B, fixed and daily NBV improve mean R@100 by 7.35\% and 9.39\%,
respectively, over RQ-NTP.
}

\begin{document}
\maketitle
\section{Introduction}

Retrieval ultimately returns a ranked top-$K$ item list, and several items can
be relevant to the same history.  Its natural learning objective is therefore
item-level and multi-positive: maximize the total normalized probability of
all relevant items within the candidate set used at serving time.  OpenOneRec,
for example, evaluates Recall@K and Pass@K against up to ten relevant items.

Semantic-ID generative retrievers instead learn by teacher-forced next-token
prediction (NTP) of one SID continuation \citep{rajput2023,openonerec2025}.
At serving time, beam search generates SID tuples (may refer as SID below), invalid SIDs are
removed, and valid SIDs are expanded into items.  Proposition~1 fixes the
realized candidate pool and shows that, under singleton supervision, NTP equals
the item-level softmax retrieval loss for every model distribution if and only
if the pool-to-SID map is bijective onto the complete SID space.  Neither
condition holds in implemented systems:
multiple items can share one SID, while invalid SIDs and finite-beam
omissions leave modeled SIDs without retrieved items.  Multi-positive
evaluation introduces an additional mismatch.  NTP remains a useful route
model, but it misaligns with the implemented item-ranking objective.

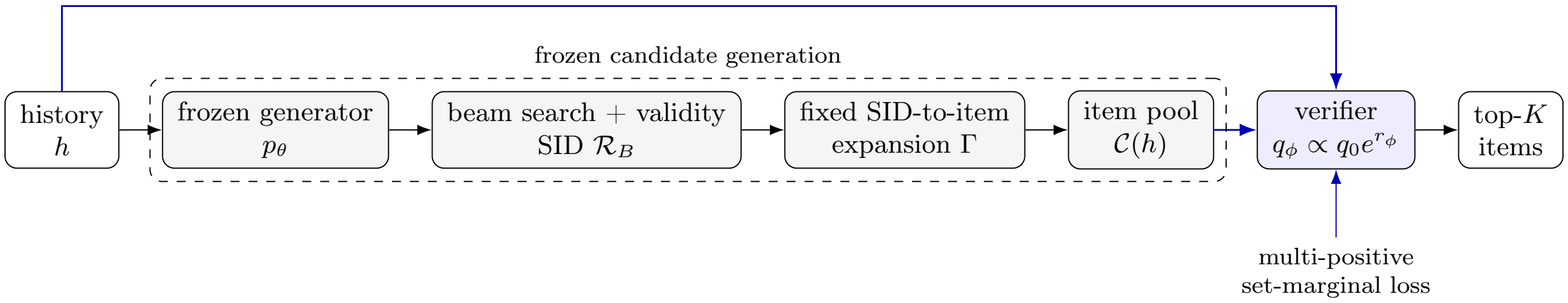
\begin{figure*}[t]
  \centering
  \resizebox{0.98\textwidth}{!}{%
  \begin{tikzpicture}[
    node distance=5mm and 5mm,
    >=Latex,
    box/.style={draw, rounded corners, align=center, minimum height=9mm,
      inner xsep=5pt, font=\small},
    frozen/.style={box, fill=black!4},
    learned/.style={box, fill=blue!7},
    note/.style={align=center, font=\footnotesize}
  ]
    \node[box] (history) {history\\$h$};
    \node[frozen, right=of history] (generator) {frozen generator\\$p_\theta$};
    \node[frozen, right=of generator] (beam) {beam search + validity\\SID $\mathcal R_B$};
    \node[frozen, right=of beam] (expand) {fixed SID-to-item\\expansion $\Gamma$};
    \node[frozen, right=of expand] (pool) {item pool\\$\mathcal C(h)$};
    \node[learned, right=of pool] (ranker)
      {verifier\\$q_\phi\propto q_0e^{r_\phi}$};
    \node[box, right=of ranker] (topk) {top-$K$\\items};

    \draw[->] (history) -- (generator);
    \draw[->] (generator) -- (beam);
    \draw[->] (beam) -- (expand);
    \draw[->] (expand) -- (pool);
    \draw[->, blue!70!black, line width=0.6pt] (pool) -- (ranker);
    \draw[->] (ranker) -- (topk);

    \coordinate (historylane) at ([yshift=10mm]generator.north);
    \draw[->, blue!70!black, line width=0.6pt]
      (history.north) |- (historylane) -| (ranker.north);

    \node[draw, dashed, rounded corners, fit=(generator)(beam)(expand)(pool),
      inner sep=4pt, label={[font=\footnotesize]above:frozen candidate generation}] {};
    \node[note, text width=25mm, below=8mm of ranker] (labels)
      {multi-positive\\set-marginal loss};
    \draw[->, blue!70!black] (labels.north) -- (ranker.south);
  \end{tikzpicture}}
  \caption{The $N$-best verifier.  Frozen history states and the grounded item
  pool are its two inputs.  The generator and candidate set remain fixed; NBV
  changes only the item ordering.}
  \label{fig:overview}
\end{figure*}

The \emph{$N$-best Verifier} (NBV) runs a pretrained generative retriever's
implemented beam decoder and converts
the resulting item list into a post-training example.  Relevant items present
  in the list form one or more positive sets; the remaining generated items are
  hard negatives.  A verifier consumes frozen history representations,
  candidate SID embeddings, and base sequence scores, and learns an additive
  correction with a multi-positive set-marginal softmax loss.  An optional pairwise loss
  encodes ordered action preferences.  The generator, decoder, and
SID-to-item map are unchanged.  Consequently, NBV cannot recover a relevant
item absent from the candidate pool, but it directly addresses relevant items
that were generated and ranked below $K$.  Figure~\ref{fig:overview}
summarizes this fixed-support separation.

Post-training uses the same beam decoding, SID-to-item grounding, and item-level
candidate pools as evaluation while the generator remains frozen.

Prior work aligns generative likelihood with ranking by updating the generator,
jointly training an item scorer, or modifying prefix expansion
\citep{tang2024gr2,mekonnen2025ddro,yang2026bear,yu2026apao,fu2026rankgr,
yang2026rgd,tikhonovich2026,lipkina2026,liu2026recochain}.  NBV targets the
complementary regime in which generator parameters and realized candidate
support remain fixed.

Freezing the retriever is useful when full post-training is impractical or the
original training mixture is unavailable, as with open-weight checkpoints.
NBV trains only the verifier from task labels, frozen generator
representations, and sequence scores; candidate generation remains unchanged.

A recent generative verifier \citep{zhang2026verifiers} trains a second autoregressive
identifier model from single next-item continuations, does not construct a
candidate pool during training, and combines retriever and verifier rankings by
reciprocal-rank fusion.  NBV instead materializes the implemented, grounded item
pool and learns a parallel item-level residual from all in-pool positives and
the generator's own distractors.  The contribution is therefore the
pool- and grounding-aware formulation and analysis, rather than either the
generic verifier pattern or a new generic multi-positive loss.

The contributions are:

\begin{enumerate}
  \item We characterize the mismatch between sequence NTP and implemented
  item retrieval.  Under singleton supervision and a fixed realized pool, the
  two losses agree for every model distribution if and only if the pool-to-SID
  map is bijective onto the complete SID space; finite decoding and SID
  collisions violate these conditions.
  \item Building on an existing set-marginal objective, NBV trains an additive
  residual on the frozen retriever's own grounded lists, using all in-pool
  positives and generated hard negatives.  It supports set-valued relevance
  and structured preferences without changing generation or beam decoding.
  \item Experiments on four released OpenOneRec backbones and two tasks isolate
  SID-to-item grounding, beam-width scaling, loss--retrieval alignment,
  supervision and negative construction, action preferences, and scoring
  architecture through a parameter-matched DIN control; YaMBDa-5B
  extends the study to music retrieval.
\end{enumerate}

\section{Problem formulation}

Let $\mathcal I$ denote the item catalog, $h$ a user history, $i\in\mathcal I$
an item, and $c(i)=(c_1,\ldots,c_M)$ its semantic-ID tuple; multiple items
may share one SID tuple.  Let $P(h)\subseteq\mathcal I$ be the items considered
relevant to history $h$ (positive).  The generator $\theta$ is trained on a
ground-truth sequence $c^\star$ with
teacher-forced next-token likelihood
\begin{equation}
  \mathcal{L}_{\mathrm{NTP}}(\theta)
  =\mathbb{E}_{(h,c^\star)}\!\left[
    -\sum_{m=1}^{M}\log p_\theta(c_m^\star\mid h,c_{<m}^\star)
  \right].
  \label{eq:ntp}
\end{equation}
For a realized SID sequence, the accumulated autoregressive score is
\begin{equation}
  \begin{aligned}
    s_0(i,h)
    &= \log p_{\theta}(c(i)\mid h) \\
    &= \sum_{m=1}^{M}\log p_{\theta}(c_m(i)\mid h,c_{<m}(i)).
  \end{aligned}
  \label{eq:base-score}
\end{equation}
The inference-time negative log-likelihood (NLL) is
$\ell_0(i,h)=-s_0(i,h)$.  Items sharing a SID also share this score; a fixed
policy $\pi$ orders them.  At serving, validity-filtered Beam-$B$ decoding yields
$\mathcal R_B(h)=(r_1,\ldots,r_J)$, $J\le B$.  The map $\Gamma_\pi$ expands each
route into ordered catalog item identifiers (PIDs); the lists are concatenated,
stably deduplicated, and capped at $N_{\max}$:
\begin{equation}
  \begin{aligned}
    \mathcal{R}_B(h)&=\operatorname{Valid}\!\left(\operatorname{Beam}_B(p_\theta,h)\right),\\
    \mathcal U_B^\pi(h)&=\left[\Gamma_\pi(r_1),\Gamma_\pi(r_2),\cdots,\Gamma_\pi(r_J) \right]\\
    \mathcal{C}_{B,N_{\max}}^\pi(h)
      &=\operatorname{First}_{N_{\max}}\!\left[
        \operatorname{StableDedup}\!\left(\mathcal U_B^\pi(h)\right)\right].
  \end{aligned}
  \label{eq:candidate-set}
\end{equation}
Set $N=N_{\max}$ and $n_h=|\mathcal C(h)|\le N$.  Thus ``$N$-best''
denotes the capped item list induced by the $B$ decoded routes and fixed
grounding; generally $N\ne B$ because one route may expand to several PIDs.
NBV only reorders $\mathcal C(h)$, so absent relevant items remain misses.  The
resulting order is evaluated using Recall@$K$ and Pass@$K$.

\section{$N$-best verifier}

\subsection{Frozen candidate generation, trainable ordering}

For each training history, the implemented beam-and-validity pipeline produces a candidate pool
$\mathcal C(h)$.  Relevant items present in this set form the positive sets;
other generated candidates form the in-pool distractor set (hard negatives).
Conditioning the frozen route scores on this realized item pool gives the base
distribution
\begin{equation}
  q_0(i\mid h,\mathcal C)
  =\frac{\exp s_0(i,h)}
  {\sum_{j\in\mathcal C(h)}\exp s_0(j,h)},
  \qquad i\in\mathcal C(h).
  \label{eq:base-pool-softmax}
\end{equation}
Here and below, $\mathcal C$ abbreviates $\mathcal C(h)$.  Because $s_0$ is
the log-likelihood of $i$'s SID sequence, $q_0$ is a finite-pool normalization of
route likelihoods, not a probability distribution over the full item catalog;
items sharing a SID receive the same base score.

Let $r_\phi(i\mid h,\mathcal C)$ be the candidate's learned residual
log-potential, defined by the verifier architecture below.  NBV exponentially
tilts the base distribution:
\begin{equation}
  \begin{aligned}
    Z_\phi(h,\mathcal C)
      &=\sum_{j\in\mathcal C(h)}q_0(j\mid h,\mathcal C)
        e^{r_\phi(j\mid h,\mathcal C)},\\
    q_\phi(i\mid h,\mathcal C)
      &=\frac{q_0(i\mid h,\mathcal C)e^{r_\phi(i\mid h,\mathcal C)}}
        {Z_\phi(h,\mathcal C)}.
  \end{aligned}
  \label{eq:nbv-tilt}
\end{equation}
The residual is an unconstrained ranking potential, not a calibrated log
probability or an identified likelihood ratio.  Equivalently,
$q_\phi=\operatorname{softmax}_{\mathcal C}(s_{\mathrm{NBV}})$ for the
unnormalized ranking logit
\begin{equation}
  s_{\mathrm{NBV}}(i\mid h,\mathcal C)
  =s_0(i,h)+r_\phi(i\mid h,\mathcal C).
  \label{eq:verifier-score}
\end{equation}
Equation~\ref{eq:verifier-score} is evaluated only for
$i\in\mathcal{C}(h)$.
The generator parameters $\theta$, SID-sequence beam $\mathcal{R}_B(h)$, expansion
policy $\pi$, and candidate set $\mathcal{C}(h)$ are frozen.  The residual head
is initialized to zero, so training starts exactly at $q_\phi=q_0$; disabling
the residual also recovers the base ranking under the same candidate policy.
Because
Eq.~\ref{eq:verifier-score} changes only ordering, any
recall gain at cutoff $K$ on the fixed pool is attributable to ranking rather
than candidate generation.  Top-$K$ set overlap with the frozen ordering is
therefore also measured.

\subsection{Verifier architecture}

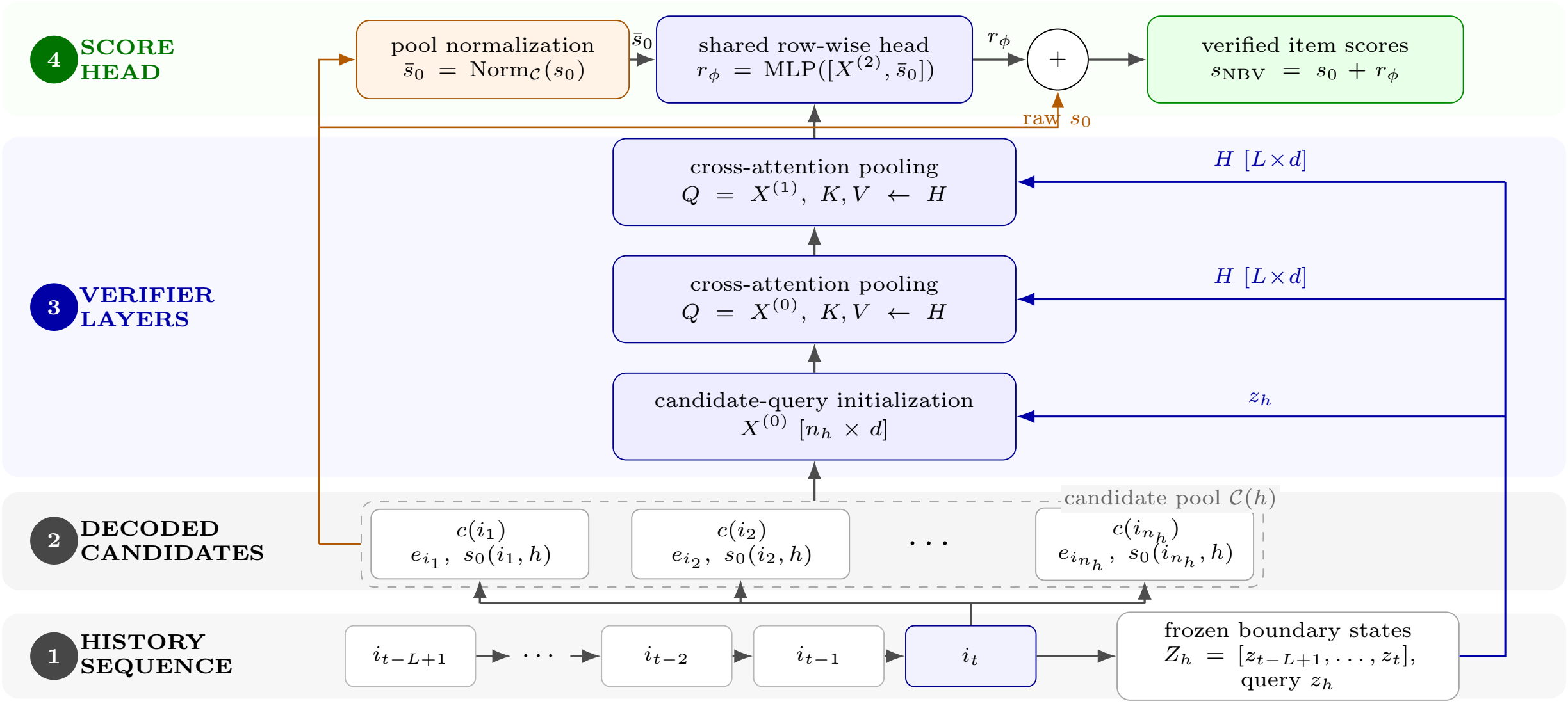
\begin{figure*}[t]
  \centering
  \resizebox{0.98\textwidth}{!}{%
  \begin{tikzpicture}[
    >=Latex,
    stage/.style={circle,fill=black!72,text=white,minimum size=5.5mm,
      inner sep=0pt,font=\scriptsize\bfseries},
    token/.style={draw=black!28,rounded corners=1mm,fill=white,
      minimum width=15mm,minimum height=7mm,align=center,font=\scriptsize},
    candidate/.style={draw=black!35,rounded corners=1mm,fill=white,
      minimum height=8mm,text width=24mm,align=center,inner xsep=1.5pt,
      font=\scriptsize},
    frozen/.style={draw=black!35,rounded corners=1.5mm,fill=white,
      align=center,minimum height=9mm,font=\scriptsize},
    module/.style={draw=blue!55!black,rounded corners=1.5mm,fill=blue!7,
      align=center,minimum height=10mm,font=\scriptsize},
    score/.style={draw=orange!65!black,rounded corners=1.5mm,fill=orange!10,
      align=center,minimum height=9mm,font=\scriptsize},
    output/.style={draw=green!55!black,rounded corners=1.5mm,fill=green!9,
      align=center,minimum height=10mm,font=\scriptsize},
    op/.style={draw,circle,fill=white,minimum size=7mm,inner sep=0pt,font=\scriptsize},
    edge/.style={->,draw=black!70,line width=0.7pt},
    bus/.style={->,blue!65!black,line width=0.65pt},
    annotation/.style={font=\scriptsize,align=center}
  ]
    \path[fill=black!3,rounded corners=2mm] (-0.45,0.00) rectangle (17.55,0.98);
    \path[fill=black!4,rounded corners=2mm] (-0.45,1.25) rectangle (17.55,2.38);
    \path[fill=blue!3,rounded corners=2mm] (-0.45,2.55) rectangle (17.55,6.47);
    \path[fill=green!2,rounded corners=2mm] (-0.45,6.70) rectangle (17.55,8.03);

    \node[stage] at (0.15,0.49) {1};
    \node[align=left,font=\scriptsize\bfseries,text width=24mm] at (1.65,0.49)
      {HISTORY\\SEQUENCE};
    \node[token] (h1) at (4.25,0.49) {$i_{t-L+1}$};
    \node[font=\small] (hdots) at (5.75,0.49) {$\cdots$};
    \node[token] (h2) at (7.20,0.49) {$i_{t-2}$};
    \node[token] (h3) at (8.95,0.49) {$i_{t-1}$};
    \node[token,draw=blue!55!black,fill=blue!5] (ht) at (10.70,0.49) {$i_t$};
    \node[frozen,text width=37mm] (hstates) at (14.35,0.49)
      {frozen boundary states\\$Z_h=[z_{t-L+1},\ldots,z_t]$, query $z_h$};
    \draw[edge] (h1) -- (hdots);
    \draw[edge] (hdots) -- (h2);
    \draw[edge] (h2) -- (h3);
    \draw[edge] (h3) -- (ht);
    \draw[edge] (ht) -- (hstates);

    \node[stage] at (0.15,1.82) {2};
    \node[align=left,font=\scriptsize\bfseries,text width=24mm] at (1.65,1.82)
      {DECODED\\CANDIDATES};
    \node[candidate] (cand1) at (5.05,1.78)
      {$c(i_1)$\\$e_{i_1},\ s_0(i_1,h)$};
    \node[candidate] (cand2) at (8.05,1.78)
      {$c(i_2)$\\$e_{i_2},\ s_0(i_2,h)$};
    \node[font=\large] (cdots) at (10.25,1.78) {$\cdots$};
    \node[candidate] (candn) at (12.70,1.78)
      {$c(i_{n_h})$\\$e_{i_{n_h}},\ s_0(i_{n_h},h)$};
    \node[draw=black!35,dashed,rounded corners=1.5mm,
      fit=(cand1)(cand2)(cdots)(candn),inner xsep=3pt,inner ysep=2pt]
      (candidatepool) {};
    \node[font=\scriptsize,text=black!60,fill=black!4,inner sep=1pt]
      at (13.00,2.30) {candidate pool $\mathcal C(h)$};
    \coordinate (decodehub) at (10.70,1.10);
    \draw[black!70,line width=0.7pt] (ht.north) -- (decodehub);
    \draw[black!70,line width=0.7pt] (5.05,1.10) -- (12.70,1.10);
    \draw[edge] (5.05,1.10) -- (cand1.south);
    \draw[edge] (8.05,1.10) -- (cand2.south);
    \draw[edge] (12.70,1.10) -- (candn.south);

    \node[stage,fill=blue!65!black] at (0.15,4.51) {3};
    \node[align=left,font=\scriptsize\bfseries,text=blue!65!black,
      text width=24mm] at (1.65,4.51) {VERIFIER\\LAYERS};
    \node[module,text width=44mm] (init) at (8.90,3.25)
      {candidate-query initialization\\
      $X^{(0)}\ [n_h\!\times\! d]$};
    \node[module,text width=44mm] (blockzero) at (8.90,4.60)
      {cross-attention pooling\\$Q=X^{(0)},\ K,V\leftarrow H$};
    \node[module,text width=44mm] (blockone) at (8.90,5.95)
      {cross-attention pooling\\$Q=X^{(1)},\ K,V\leftarrow H$};
    \draw[edge] (init.north) -- (blockzero.south);
    \draw[edge] (blockzero.north) -- (blockone.south);
    \draw[edge] (init.south |- candidatepool.north) -- (init.south);
    \coordinate (historybusbase) at (16.85,0.49);
    \coordinate (historybustop) at (16.85,5.95);
    \draw[blue!65!black,line width=0.65pt]
      (hstates.east) -- (historybusbase) -- (historybustop);
    \draw[bus] (16.85,3.25) -- node[above,annotation] {$z_h$} (init.east);
    \draw[bus] (16.85,4.60) -- node[above,annotation]
      {$H\ [L\!\times\! d]$} (blockzero.east);
    \draw[bus] (16.85,5.95) -- node[above,annotation]
      {$H\ [L\!\times\! d]$} (blockone.east);

    \node[stage,fill=green!45!black] at (0.15,7.36) {4};
    \node[align=left,font=\scriptsize\bfseries,text=green!45!black,
      text width=24mm] at (1.65,7.36) {SCORE\\HEAD};
    \node[score,text width=29mm] (norm) at (5.20,7.36)
      {pool normalization\\$\bar s_0=\operatorname{Norm}_{\mathcal C}(s_0)$};
    \node[module,text width=34mm] (head) at (8.90,7.36)
      {shared row-wise head\\$r_\phi=\operatorname{MLP}([X^{(2)},\bar s_0])$};
    \node[op] (add) at (11.70,7.36) {$+$};
    \node[output,text width=34mm] (final) at (14.55,7.36)
      {verified item scores\\$s_{\mathrm{NBV}}=s_0+r_\phi$};
    \draw[edge] (norm) -- node[above,annotation] {$\bar s_0$} (head);
    \draw[edge] (blockone.north) -- (head.south);
    \draw[edge] (head) -- node[above,annotation] {$r_\phi$} (add);
    \draw[edge] (add) -- (final);
    \coordinate (szerobusbase) at (3.20,1.78);
    \coordinate (szerobustop) at (3.20,6.58);
    \draw[orange!70!black,line width=0.65pt]
      (candidatepool.west) -- (szerobusbase);
    \draw[orange!70!black,line width=0.65pt]
      (szerobusbase) -- (szerobustop);
    \draw[orange!70!black,->,line width=0.55pt]
      (szerobustop) |- (norm.west);
    \draw[orange!70!black,->,line width=0.55pt]
      (szerobustop) -| node[pos=0.82,below,annotation] {raw $s_0$} (add.south);
  \end{tikzpicture}
  }
  \caption{Architecture of the $N$-best verifier, read bottom to top.  The
  frozen generator encodes the history sequence; beam decoding and fixed
  grounding produce candidate items, each with an embedding and base score.
  Each of the $n_h$ candidate rows is a query; the $L$ history states are keys
  and values for two cross-attention pooling blocks.  The row-wise score head
  combines each history-conditioned candidate with normalized $s_0$ to predict
  $r_\phi$; raw $s_0$ is added only at the output.  Candidates share parameters
  but do not attend to one another.}
  \label{fig:verifier-architecture}
\end{figure*}

For each history, the frozen generator exposes the last $L$ item-boundary hidden
states $Z_h\in\mathbb{R}^{L\times d_0}$ and history-boundary state
$z_h\in\mathbb{R}^{d_0}$.  Each candidate contributes the sum of its $M$
frozen SID embeddings,
\begin{equation}
  e_i=\sum_{m=1}^{M}E_m(c_m(i))\in\mathbb{R}^{d_0}.
  \label{eq:candidate-token}
\end{equation}
where $E_m$ is the SID-position embedding table. Stack the $n_h=|\mathcal C(h)|$ candidate embeddings as
$E_{\mathcal C}\in\mathbb{R}^{n_h\times d_0}$.  The verifier is a
candidate-conditioned attention pooler: every decoded candidate supplies one
query row, while the $L$ frozen history states supply keys and values.  With
verifier width $d$, the OpenOneRec instantiation is
\begin{equation}
  \begin{aligned}
    X^{(0)}
      &=\left[W_e\operatorname{LN}(e_i)
        +W_q\operatorname{LN}(z_h)\right]_{i=1}^{n_h}
        \in\mathbb{R}^{n_h\times d},\\
    H&=\operatorname{LN}(Z_h)W_Z\in\mathbb{R}^{L\times d},\\
    A^{(\ell)}&=\operatorname{MHA}_\ell\!\left(
      Q=\operatorname{LN}_{c,\ell}(X^{(\ell)}),
      K=V=\operatorname{LN}_{h,\ell}(H)\right),\\
    \widetilde X^{(\ell)}&=X^{(\ell)}+A^{(\ell)},\\
    X^{(\ell+1)}
      &=\widetilde X^{(\ell)}+
        \operatorname{FFN}_{\ell}(\operatorname{LN}(\widetilde X^{(\ell)})),\\
    \mathbf r_\phi(h,\mathcal C)
      &=\operatorname{MLP}\!\left(
        [X^{(2)},\operatorname{Norm}_{\mathcal C}(s_0)]\right)
        \in\mathbb{R}^{n_h},\qquad \ell\in\{0,1\}.
  \end{aligned}
  \label{eq:verifier-block}
\end{equation}
Here MHA is multi-head cross-attention; $K=V$ denotes the shared history source
before MHA's distinct learned key and value projections.  The frozen hidden
dimension is $d_0$, $E_m$ is the SID-position embedding table, and all
projection, attention, FFN, and MLP weights belong to $\phi$, and
$r_\phi(i\mid h,\mathcal C)=[\mathbf r_\phi(h,\mathcal C)]_i$.  For the
valid-candidate score vector, the normalization in Eq.~\ref{eq:verifier-block}
uses
\begin{equation}
  \begin{aligned}
    \mu_{\mathcal C}&=\frac{1}{n_h}\sum_{j\in\mathcal C}s_0(j,h),\\
    \sigma_{\mathcal C}^2&=\frac{1}{n_h}\sum_{j\in\mathcal C}
      (s_0(j,h)-\mu_{\mathcal C})^2,\\
    \bar s_{0,i}&=\frac{s_0(i,h)-\mu_{\mathcal C}}
      {\max(\sigma_{\mathcal C},10^{-6})}.
  \end{aligned}
  \label{eq:base-score-normalization}
\end{equation}
Thus $\operatorname{Norm}_{\mathcal C}(s_0)=(\bar s_{0,i})_{i\in\mathcal C}$.
The $n_h$
candidate rows are processed in parallel.  They attend to history but not to one another, so
their only pool-level coupling is
$\operatorname{Norm}_{\mathcal C}$; conditional on the pool's score statistics,
$r_\phi$ factorizes over candidates.
The multi-positive objective is listwise-normalized over $\mathcal C(h)$ even
though the scoring network has no candidate-to-candidate attention.
Because OpenOneRec candidates are represented only by their SID, two PIDs that
share a route have identical $s_0$, $e_i$, and $r_\phi$.  NBV therefore cannot
change their within-posting order $\pi$; it moves the entire SID-associated PID
block relative to other routes.  A posting-order miss can be rescued only when
moving that block changes which of its PIDs lie above the final cutoff.
Figure~\ref{fig:verifier-architecture} summarizes this architecture, with
$n_h=|\mathcal C(h)|$ candidates in the realized item pool.

\subsection{Multi-positive set-marginal supervision and its relation to NTP}
OpenOneRec \citep{openonerec2025} evaluates Recall@K and Pass@K against up to
ten items relevant to a user.  Its NTP objective supplies one positive next
token for each history prefix.  NBV instead uses the relevant item set
$P(h)=\{y_1,\ldots,y_{T_h}\}$ as simultaneous positives for one ranking context.

Let $P^{\mathcal C}(h)=P(h)\cap\mathcal C(h)$.  We adopt the standard
multi-positive set-marginal form used by multiple-instance noise-contrastive
estimation (MIL-NCE) \citep{miech2020milnce}, applying it to the exponentially
tilted distribution in Eq.~\ref{eq:nbv-tilt}.  For a supervised history it
minimizes
\begin{equation}
  \mathcal{L}_{\mathrm{MP}}(h)
  =-\log\sum_{p\in P^{\mathcal C}(h)}q_\phi(p\mid h,\mathcal C).
  \label{eq:multi-positive}
\end{equation}
Training averages Eq.~\ref{eq:multi-positive} over histories with at least one
in-pool positive and one distractor.  Other histories are omitted from the
supervised average (zero gradient) but remain misses in evaluation.
This objective increases the aggregate probability of retrieved relevant
positives; it does not require every positive to receive the same score.  It
is not itself a methodological novelty of NBV: its role here is to align
training with set-valued relevance on the exact grounded serving pool.  It
is distinct from ListNet-style distribution matching \citep{cao2007}, used
in CODER's listwise KL-divergence loss \citep{zerveas2022coder}.  For a fixed
target relevance distribution $w(h)$, the latter's score-dependent term is
\begin{equation}
  \begin{aligned}
    \mathcal L_{\rm dist}(h)
      &=-\sum_{i\in\mathcal C(h)}w_i(h)
        \log q_\phi(i\mid h,\mathcal C),\\
    &\hspace{12mm} w_i(h)\ge0,
      \qquad \sum_i w_i(h)=1.
  \end{aligned}
  \label{eq:distribution-matching-loss}
\end{equation}
This encourages allocation according to the target relevance distribution;
Eq.~\ref{eq:multi-positive} instead rewards total positive-set mass and can
concentrate probability on a subset of co-valid positives.  The two objectives
are not interchangeable.

For a single retrieved positive $y$, Eq.~\ref{eq:multi-positive} reduces to item-level cross-entropy,
\begin{equation}
  \begin{aligned}
    \mathcal L_{\rm item}(y,h)
    &=-s_{\mathrm{NBV}}(y\mid h,\mathcal C)
      +\log\!\sum_{i\in\mathcal C(h)}e^{s_{\mathrm{NBV}}(i\mid h,\mathcal C)},\\
    \mathcal L_{\rm item}(y,h)
    &\ge \log \operatorname{rank}_{\mathcal C(h)}(y).
  \end{aligned}
  \label{eq:item-rank-bound}
\end{equation}
Here rank is the target's position after applying the implemented tie rule; it is
at most the number of items with score at least
$s_{\mathrm{NBV}}(y\mid h,\mathcal C)$, which
gives the bound.

The next proposition states when NTP optimizes this retrieval
objective.  Disabling the residual reduces Eq.~\ref{eq:nbv-tilt} to $q_0$.
Substituting $s_0(i,h)=\log p_\theta(c(i)\mid h)$ into
Eq.~\ref{eq:multi-positive} then gives
\begin{equation}
  \mathcal L_{\rm ret}^{\theta}(P,h)=
  -\log\frac{\sum_{i\in P^{\mathcal C}(h)}p_\theta(c(i)\mid h)}
  {\sum_{j\in\mathcal C(h)}p_\theta(c(j)\mid h)}.
  \label{eq:base-retrieval-loss}
\end{equation}

\paragraph{Proposition 1 (when NTP equals multi-positive retrieval).}
Fix $h$, its realized candidate pool $\mathcal C=\mathcal C(h)$, and its
grounding map while varying the model distribution.  Assume singleton
supervision $P^{\mathcal C}(h)=\{y\}$ and strictly positive probabilities over
the complete SID-sequence space $\mathcal S$.  Equality
$\mathcal L_{\rm ret}^{\theta}(\{y\},h)=
-\log p_\theta(c(y)\mid h)$ for every target and every sequence distribution
holds if and only if (i) $c:\mathcal C(h)\to\mathcal S$ is injective and
(ii) $c(\mathcal C(h))=\mathcal S$.  The proof is given in
Appendix~\ref{app:ntp-reduction}.

Neither condition holds in implemented semantic-ID retrieval.  Multiple PIDs can
share one SID, violating injectivity, while invalid SIDs and routes absent
from the finite beam violate surjectivity.  Evaluation is additionally
multi-positive.  Under a bijection, its exact sequence analogue would be the
set-marginal loss
$-\log\sum_{s\in c(P^{\mathcal C}(h))}p_\theta(s\mid h)$; ordinary NTP is only
its singleton special case.  NBV therefore materializes the implemented item pool
and optimizes its multi-positive ordering directly.

\section{Experiments}

\subsection{Tasks and protocol}
\label{sec:openonerec}

Table~\ref{tab:protocols} summarizes the datasets and retrieval budgets.  Both
tasks share the 15.88M-item catalog and $B=N_{\max}=512$; Ads Rec has usable
labels for only a subset of eligible training and validation histories.

\begin{table}[h]
  \centering
  \footnotesize
  \caption{OpenOneRec dataset statistics and evaluation settings.}
  \label{tab:protocols}
  \setlength{\tabcolsep}{3pt}
  \begin{tabular}{lrr}
    \toprule
    & Short Video Rec & Ads Rec \\
    \midrule
    Training labeled/total & 140,621 / 140,621 & 108,927 / 132,620 \\
    Validation labeled/total & 15,624 / 15,624 & 12,129 / 14,735 \\
    Test examples & 38,781 & 27,677 \\
    Catalog PIDs & 15.88M & 15.88M \\
    Beam width $B$ & 512 & 512 \\
    Item-pool cap $N_{\max}$ & 512 & 512 \\
    \bottomrule
  \end{tabular}
\end{table}

\begin{table*}[!t]
  \centering
  \scriptsize
  \renewcommand{\arraystretch}{0.80}
  \caption{OpenOneRec Recall@32 (R@32) / Pass@32 (\%).  Short Video Rec and Ads Rec
  are evaluated across the four released backbones; recent Short Video Rec
  systems are summarized by their metric-wise published best.}
  \label{tab:openonerec-setmass}
  \setlength{\tabcolsep}{2.5pt}
  \begin{tabular}{lcccc}
    \toprule
    System / backbone & Published & B512 NLL & DIN & NBV \\
    \midrule
    \multicolumn{5}{l}{\textbf{A. Short Video Rec}} \\
    Metric-wise prior best$^\dagger$ & 3.920 / 23.990 & N/A & N/A & N/A \\
    \addlinespace
    \multicolumn{5}{l}{\emph{Released OpenOneRec backbones}} \\
    OneRec-1.7B & 2.720 / 17.100 & 4.517 / 24.865
      & $5.122\pm0.020$ / $28.419\pm0.212$
      & \textbf{5.177\(\boldsymbol{\pm}\)0.031 / 28.676\(\boldsymbol{\pm}\)0.214} \\
    OneRec-1.7B-Pro & 2.740 / 17.060 & 4.547 / 24.693
      & $5.146\pm0.015$ / $28.309\pm0.169$
      & \textbf{5.201\(\boldsymbol{\pm}\)0.025 / 28.694\(\boldsymbol{\pm}\)0.251} \\
    OneRec-8B & 3.550 / 21.040 & 5.317 / 28.566
      & \textbf{6.067\(\boldsymbol{\pm}\)0.041 / 32.714\(\boldsymbol{\pm}\)0.255}
      & $6.044\pm0.015$ / $32.628\pm0.071$ \\
    OneRec-8B-Pro & 3.690 / 21.220 & 5.269 / 27.573
      & $5.881\pm0.056$ / $31.245\pm0.360$
      & \textbf{5.992\(\boldsymbol{\pm}\)0.022 / 31.876\(\boldsymbol{\pm}\)0.109} \\
    \midrule
    \multicolumn{5}{l}{\textbf{B. Ads Rec}} \\
    OneRec-1.7B & 7.031 / 20.320 & 5.029 / 14.492
      & $8.893\pm0.097$ / $24.944\pm0.139$
      & \textbf{9.585\(\boldsymbol{\pm}\)0.102 / 26.607\(\boldsymbol{\pm}\)0.169} \\
    OneRec-1.7B-Pro & 7.373 / 21.303 & 5.265 / 15.287
      & $9.388\pm0.104$ / $26.160\pm0.224$
      & \textbf{9.828\(\boldsymbol{\pm}\)0.100 / 27.079\(\boldsymbol{\pm}\)0.124} \\
    OneRec-8B & 8.810 / 25.097 & 6.977 / 20.143
      & $10.325\pm0.062$ / $28.462\pm0.161$
      & \textbf{10.732\(\boldsymbol{\pm}\)0.089 / 29.352\(\boldsymbol{\pm}\)0.175} \\
    OneRec-8B-Pro & 9.673 / 27.185 & 7.588 / 21.827
      & $10.943\pm0.083$ / $30.091\pm0.175$
      & \textbf{11.328\(\boldsymbol{\pm}\)0.059 / 30.719\(\boldsymbol{\pm}\)0.136} \\
    \bottomrule
  \end{tabular}
  \parbox{0.96\textwidth}{\scriptsize Short Video Rec and Ads Rec rows use
  their test sets.  DIN and NBV values are mean $\pm$ sample
  standard deviation over three seeds and use the identical beam-width-512
  item pool, frozen inputs, residual composition, and parameter budget;
  B512 NLL ranks by $s_0$ (equivalently $q_0$).  No significance
  test is implied by differences among the three-seed means.  Bold marks the
  highest mean among the three matched B512 methods in each row and metric.
  ``Published'' is the released Beam-32 result.  $^\dagger$The R@32 and Pass@32 maxima come from
  TextRec+SAGE and SeqLLM+RL, respectively, among ReCast, SmartGR, SeqLLM+RL,
  and TextRec+SAGE \citep{zhang2026recast,zhang2026smartgr,li2026seqllm,xie2026sage}.
  Beam-32 and Beam-512 are separate approximate decodes and need not
  be nested because beam pruning changes the surviving prefixes; the controlled
  comparison is among the three B512 columns on the identical item pool.}
\end{table*}

\paragraph{Matched DIN control.}
To isolate scoring architecture, we train a DIN residual ranker with the same
frozen Beam-512 pools, SID embeddings, history states, normalized base score,
set-mass loss, optimizer, and validation-only selection as NBV.  The DIN
adaptation \citep{zhou2018din} does not assume a separately exported raw-UIH
feature table.  The generator prompt already contains the interaction history;
its frozen states at the last 31 SID-end boundaries form DIN's contextual
behavior sequence.  Each candidate conditions a local activation network and
masked weighted history sum, and an MLP predicts its residual from the pooled
history, query, candidate, and normalized base score.  Thus this is a DIN-style
pooler over frozen contextual states, not a reproduction of DIN's raw-ID CTR
pipeline; Appendix~\ref{app:din-control} gives the exact construction.  Widths match NBV's trainable parameter count within
0.1\%; all learned rankers serve as $s_0+r$ and initialize the final residual
layer to zero.  The comparison holds the generator, candidate pool,
representations, supervision, and parameter budget fixed.

\paragraph{Scorer-only cost.}
Table~\ref{tab:scorer-cost} reports matched ranker cost.  QPS counts complete
histories, each with 512 candidates and 31 history states.  DIN requires
2.46--3.20$\times$ NBV's latency under this scorer-only benchmark.

\begin{table}[t]
  \centering
  \scriptsize
  \setlength{\tabcolsep}{1.7pt}
  \caption{Incremental ranker cost on one NVIDIA B200 at batch 64.  Latency is
  mean milliseconds per batch; QPS is histories per second; memory is peak
  allocated GB.  Parameters are matched rather than ranked; bold marks lower
  latency and memory and higher QPS within each width.}
  \label{tab:scorer-cost}
  \begin{tabular}{@{}rlrrrr@{}}
    \toprule
    $d_0$ & Ranker & Params & Latency & QPS & Memory \\
    \midrule
    2,048 & NBV & 3,232,515 & \textbf{3.168} & \textbf{20,203} & \textbf{0.826} \\
          & DIN & 3,231,912 & 10.149 & 6,306 & 3.555 \\
    4,096 & NBV & 4,817,667 & \textbf{4.777} & \textbf{13,396} & \textbf{1.625} \\
          & DIN & 4,817,064 & 11.747 & 5,448 & 3.943 \\
    \bottomrule
  \end{tabular}
  \parbox{0.98\columnwidth}{\scriptsize Each row uses 20 warmup and 100 timed
  iterations.  Measurements exclude the shared frozen-generator pass, beam
  search, candidate construction, and sorting; they are not end-to-end serving
  latency or throughput.}
\end{table}

\paragraph{Short Video Rec.}
Experiments use the Short Video Rec task from OpenOneRec's Recommendation
Instruction-Following (RecIF) benchmark
\citep{openonerec2025} and its four released checkpoints: OneRec-1.7B,
OneRec-1.7B-Pro, OneRec-8B, and OneRec-8B-Pro.  Removing 5,829 empty-target
records from the 162,074 public split-0 records and applying a deterministic
user split gives 140,621 training and 15,624 validation examples.  The
38,781-example test set is reserved for final evaluation.  Because split~0 was
used to train the released generators, the validation examples are held out
from NBV training but are not necessarily unseen by the generators.

Each example provides an ordered list of up to ten relevant PIDs.  Evaluation uses the complete set
and the subsets associated with long-view, like, forward, and follow actions.
For OpenOneRec, the official vLLM decoder performs unconstrained beam search.
Only completed SID that match the catalog are retained.  Each valid
route is expanded through the OpenOneRec PID posting list; the released
popularity order is applied within each posting before global PID
deduplication and truncation to 512 items.  Base NLL and NBV score exactly this
grounded candidate set.

The verifier architecture and optimization recipe are selected on OneRec-1.7B
validation and applied unchanged to all four backbones; checkpoints are also
selected on validation.  Appendix~\ref{app:implementation} gives the complete training,
decoding, and checkpoint-selection details.

Architecture, loss, and checkpoint choices are fixed on validation.  Candidate
pools are built from history alone with the released SID-to-PID map and
popularity fields; targets are joined only after ranking to compute metrics.

\vspace{-0.80\baselineskip}
\paragraph{Ads Rec.}
All four released backbones are also evaluated on the OpenOneRec Ads Rec task.  The
task shares Short Video Rec's 15.88M-item SID catalog and its released table
also contains 162,074 records.  Label-independent eligibility yields
132,620 training and 14,735 validation histories; 108,927 and 12,129 of these,
respectively, have usable positive labels.  The stopping epoch is selected on
validation independently for each backbone, followed by one evaluation on all
27,677 test histories under the same matched protocol as Short Video Rec.

\subsection{Metrics}

Recall@K is the fraction of an example's target set appearing in the first $K$
items; Pass@K, equivalently hit rate at $K$, is one when at least one target
appears.  Each family is
macro-averaged over examples for which that family is defined, retaining
candidate-generation misses within that denominator.  OpenOneRec action recall is averaged
over examples containing at least one target with the corresponding action
label.
For any metric $Q$, relative improvement is
$100(Q_{\mathrm{NBV}}-Q_{\mathrm{base}})/Q_{\mathrm{base}}$; the default
reference is Beam-512 NLL on the identical item pool unless a row explicitly
states ``vs. Beam-32.''  OpenOneRec matched-ranker results average three seeds
unless a table or figure explicitly marks a configuration as single-seed.
The YaMBDa daily tables report one finalized ranking/evaluation chain per
system and do not estimate across-seed variability.

\section{Results}

\subsection{Main results}

Table~\ref{tab:openonerec-setmass} reports test results.  On Short Video Rec,
Beam-512 NLL already exceeds published results; NBV improves over it by
13.7--14.6\% in Recall@32 and 14.2--16.2\% in Pass@32 across all backbones.  On
Ads Rec's identical Beam-512 pools, NBV gains 3.740--4.563 Recall and
8.892--12.115 Pass points over NLL; it also exceeds the stronger published
Beam-32 baseline by 17.1--36.3\% and 13.0--30.9\%, respectively.
DIN improves over Beam-512 NLL in all 16 task--backbone--metric comparisons but
trails NBV in 14, exceeding its mean only on 8B Short Video Recall and Pass.
Because each learned result uses only three seeds, these differences are
descriptive rather than evidence of statistical superiority.

\vspace{-0.80\baselineskip}
\paragraph{Residual-scale ablation.}

The primary method fixes the unit composition in
Eq.~\ref{eq:verifier-score}.  For this diagnostic only, define
$s_{\phi,\alpha}=s_0+\alpha r_{\phi,\alpha}$ and train separate verifiers with
$\alpha\in\{0.5,1,2\}$, as reported in
Table~\ref{tab:verifier-control}.  Their means differ by at most 0.006 Recall
and 0.037 Pass points, within the reported seed standard deviations; quality
is therefore insensitive over this range.  Because each residual head is
trained separately, $\alpha$ is an optimization parameterization rather than
a probabilistically identified mixture weight; the final layer can absorb any
positive scale.  We use the unit composition elsewhere.

\begin{table}[t]
  \centering
  \footnotesize
  \setlength{\tabcolsep}{2.3pt}
  \caption{OneRec-1.7B Short Video Rec score composition and top-32 overlap on test.
  A trained row uses the displayed score during both optimization
  and evaluation; all methods rank the identical Beam-512 pool, and every
  learned row has 3.23M trainable parameters.}
  \label{tab:verifier-control}
  \begin{tabular}{lrr}
    \toprule
    \multicolumn{3}{l}{\textbf{A. Retrieval quality (\%)}} \\
    Training score & R@32 & Pass@32 \\
    \midrule
    NLL, $\alpha=0$ & 4.517 & 24.865 \\
    NBV, trained $\alpha=0.5$ & {\bfseries\boldmath $5.183\pm0.018$} & {\bfseries\boldmath $28.713\pm0.127$} \\
    NBV, trained $\alpha=1$ & $5.177\pm0.031$ & $28.676\pm0.214$ \\
    NBV, trained $\alpha=2$ & $5.177\pm0.035$ & $28.696\pm0.252$ \\
    Pool oracle & 9.467 & 49.421 \\
    \bottomrule
  \end{tabular}
  \par\smallskip
  \footnotesize
  \setlength{\tabcolsep}{1.2pt}
  \begin{tabular}{lrrrr}
    \toprule
    \multicolumn{5}{l}{\textbf{B. Example-averaged top-32 Jaccard}} \\
      & $\alpha=0$ & $\alpha=.5$ & $\alpha=1$ & $\alpha=2$ \\
    \midrule
    $\alpha=0$ & 1.000 & .404 & .423 & .431 \\
    $\alpha=.5$ & .404 & 1.000 & .779 & .745 \\
    $\alpha=1$ & .423 & .779 & 1.000 & .881 \\
    $\alpha=2$ & .431 & .745 & .881 & 1.000 \\
    \bottomrule
  \end{tabular}
  \parbox{0.98\columnwidth}{\scriptsize Learned rows report three-seed mean
  $\pm$ sample standard deviation; differences among the finite-$\alpha$ rows
  are within seed variation.  Bold marks the highest learned mean; the
  label-informed pool oracle is an upper bound rather than a trained method.
  Panel B pairs matching seed IDs, averages
  query-level Jaccard within each seed, then reports the three-seed mean.}
\end{table}

Jaccard@32 is the intersection-over-union of two top-32 sets, with one denoting
identical sets.  Finite-$\alpha$ verifiers share 27.1--29.9 items on average,
but share only 18.1--18.9 with NLL: $\alpha$ modestly changes NBV's selected
set, whereas NBV substantially changes NLL's.  Subsequent results use the
unit composition in Eq.~\ref{eq:verifier-score}.
The label-informed pool oracle ranks every in-pool target before every
non-target, so its gap isolates remaining ranking headroom within the fixed
candidate set.

The remaining sections examine why Beam-512 NLL helps Short Video Rec but hurts Ads Rec
(RQ1), test-time search scaling (RQ2), loss--retrieval alignment (RQ3),
supervision and negative construction (RQ4), structured action preferences
(RQ5), whether a standalone ranker can replace the verifier (RQ6), and
a separately trained music-recommendation study (RQ7).

\FloatBarrier
\subsection{RQ1: Why does NLL@B512 help Short Video Rec but hurt Ads Rec?}
\label{sec:grounding}
Beam expansion can improve SID-level coverage without improving item-level
retrieval.  A SID collision occurs when distinct PIDs share the same SID and
therefore inherit identical generator likelihood scores.  Full SID-to-PID
expansion can allocate several top-32 positions to these items, ordered by the
released posting policy, and displace positives associated with other SIDs.
In the matched OneRec-1.7B comparison, replacing native Beam-32 retrieval
(one PID per SID) with full-expansion Beam-512 likelihood ranking increases
Short Video Rec Recall@32 from 2.711\% to 4.517\%, but reduces Ads Rec from
7.031\% to 5.029\%.  Because this comparison changes both decoding width and
grounding policy, it does not isolate their effects.
The fixed native Beam-32 control in Table~\ref{tab:grounding-analysis} isolates
SID-to-PID expansion.  Full expansion minimally changes Short Video Rec
Recall@32 (2.711\% to 2.743\%), but reduces Ads Rec from 7.031\% to 4.506\%.
The Ads degradation is therefore present at fixed beam width, implicating
item expansion and ordering rather than search width alone.
\begin{table}[t]
  \centering
  \footnotesize
  \renewcommand{\arraystretch}{0.75}
  \caption{Beam-32 grounding analysis for OneRec-1.7B.  The SID-to-PID
  grounding policy changes from one PID per SID to full posting expansion;
  NLL and NBV then rank the identical expanded item pool.  NBV is the fixed
  Beam-512-trained verifier applied without retraining.  Recall and Pass values
  are percentages; NBV values are three-seed means.}
  \label{tab:grounding-analysis}
  \setlength{\tabcolsep}{1.4pt}
  \begin{tabular}{@{}llrr@{}}
    \toprule
    Task & Item policy & R@32 & Pass@32 \\
    \midrule
    Short Video Rec & One PID/SID & 2.711 & 16.980 \\
          & Full posting, NLL & 2.743 & 17.047 \\
          & Full posting, NBV & \textbf{2.769} & \textbf{17.235} \\
    \midrule
    Ads Rec & One PID/SID & \textbf{7.031} & \textbf{20.320} \\
          & Full posting, NLL & 4.506 & 13.365 \\
          & Full posting, NBV & 6.460 & 18.746 \\
    \bottomrule
  \end{tabular}
  \parbox{0.98\columnwidth}{\scriptsize One-PID-per-SID $\rightarrow$
  full-posting changes only grounding; full-posting NLL $\rightarrow$ NBV
  changes only scoring on the same item pool.  Bold marks the best value within
  each task.}
\end{table}
\paragraph{SID collisions in retrieved items.}
For each query, we take the first 32 valid SIDs produced by a fixed Beam-512
search and expand them into PID candidates (Table~\ref{tab:collision-crowding}).
Both tasks use the same SID-to-PID mapping.  These lists are not obtained by
rerunning the decoder with a beam width of 32.
\begin{table}[t]
  \centering
  \footnotesize
  \setlength{\tabcolsep}{3pt}
  \caption{SID collisions and relevant items retained in the top 32 for
  OneRec-1.7B.  Candidate PID lists use the first 32 valid SIDs from a fixed
  Beam-512 search.}
  \label{tab:collision-crowding}
  \begin{tabular}{lrr}
    \toprule
    Top-32 retrieval statistic & Short Video Rec & Ads Rec \\
    \midrule
    Mean PIDs per SID in top 32 & 1.187 & 2.150 \\
    Retrieved SIDs with collisions (\%) & 6.362 & 24.330 \\
    Relevant candidates retained in top 32 (\%) & 98.09 & 58.53 \\
    \bottomrule
  \end{tabular}
  \parbox{0.98\columnwidth}{\scriptsize The collision row counts SIDs separately
  for each query; a SID has a collision when at least two returned PIDs share
  it.  The last row is the fraction of relevant candidate items appearing in
  the top 32, with counts summed across queries.  It excludes relevant items
  absent from the candidate pool and is not the benchmark's Recall@32.}
\end{table}
More retrieved SIDs are shared by multiple PIDs in Ads (24.33\% versus
6.36\%; Table~\ref{tab:collision-crowding}).  Among relevant items already
present in the candidate pool, only 58.53\% remain in the final top 32,
compared with 98.09\% for Short Video Rec.  The audit attributes 1,945 of
2,994 relevant-item hits lost relative to native Beam-32 (approximately 65\%)
to SID collisions or the popularity order of items sharing a SID; the remainder
are associated with lower-ranked SIDs.  With the decoded SIDs fixed, limiting
each SID to two PIDs raises Ads Recall@32 from 5.029\% to 7.187\%, without
retraining the generator.  This improvement provides evidence that returning
multiple PIDs for one SID contributes substantially to the Ads regression,
although it does not explain every error.
\paragraph{Partial recovery by NBV.}
On the identical expanded native Beam-32 pool, NBV increases Ads Recall@32
from 4.506\% to 6.460\%, below the one-PID-per-SID baseline of 7.031\%.
NBV can reorder items with different SIDs, but PIDs sharing a SID still receive
identical scores and retain the released popularity order.  It reduces the ranking
impact of SID collisions without distinguishing relevant PIDs within a shared SID.

\subsection{RQ2: How does test-time search scale?}
\label{sec:route-scaling}

With full-posting grounding fixed, beam width controls the candidate pool
available to the same NLL or NBV scorer.  Table~\ref{tab:route-depth-scaling}
tests whether wider decoding creates useful ranking headroom.  From $B=64$
to 512, Short Video NLL/NBV R@32 rises from 3.405/3.520 to 4.517/5.177, while
Ads NBV rises from 8.035 to 9.585 but Ads NLL remains 4.940--5.032 despite its
pool growing from 158.0 to 512.0 items.  Wider decoding therefore helps only
when the scorer can exploit the resulting grounded pool; NBV does so in both
tasks, with diminishing gains beyond $B=256$, especially on Ads Rec.

\begin{table}[h]
  \centering
  \footnotesize
  \caption{Beam-width scaling with full-posting grounding for OneRec-1.7B on
  test.  Recall and Pass are percentages.}
  \label{tab:route-depth-scaling}
  \renewcommand{\arraystretch}{0.86}
  \setlength{\tabcolsep}{1.4pt}
  \begin{tabular}{lrrrrr}
    \toprule
    & & \multicolumn{2}{c}{NLL} & \multicolumn{2}{c}{NBV} \\
    \cmidrule(lr){3-4}\cmidrule(lr){5-6}
    $B$ & Mean items & R@32 & Pass@32 & R@32 & Pass@32 \\
    \midrule
    \multicolumn{6}{l}{\textbf{A. Short Video Rec}} \\
    64  & 70.6  & 3.405 & 20.353 & 3.520 & 21.120 \\
    128 & 138.7 & 3.937 & 22.591 & 4.214 & 24.382 \\
    256 & 271.6 & 4.291 & 24.056 & 4.773 & 26.945 \\
    512 & 482.9 & \textbf{4.517} & \textbf{24.865} & \textbf{5.177} & \textbf{28.676} \\
    \midrule
    \multicolumn{6}{l}{\textbf{B. Ads Rec}} \\
    64  & 158.0 & 4.940 & 14.301 & 8.035 & 22.796 \\
    128 & 267.6 & 5.030 & \textbf{14.499} & 8.962 & 24.896 \\
    256 & 460.5 & \textbf{5.032} & 14.496 & 9.447 & 26.255 \\
    512 & 512.0 & 5.029 & 14.492 & \textbf{9.585} & \textbf{26.607} \\
    \bottomrule
  \end{tabular}
  \parbox{0.98\columnwidth}{\scriptsize NBV is a three-seed mean using the
  fixed Beam-512-trained verifier without retraining (maximum s.d.: 0.11
  Recall, 0.21 Pass points).  Bold marks the best beam width within each
  task--scorer--metric column.}
\end{table}

At fixed $B=512$, increasing verifier capacity over a 48-fold parameter range
shows no reliable gain under the tested recipes; Appendix~\ref{app:capacity-scaling}
reports the sweep.

\subsection{RQ3: Does verifier loss track retrieval quality?}
\label{sec:loss-recall-alignment}

Post-training minimizes set-marginal NLL, while serving is judged by Recall@32.
A useful surrogate should improve with that retrieval metric and expose the
point at which additional optimization begins to overfit.

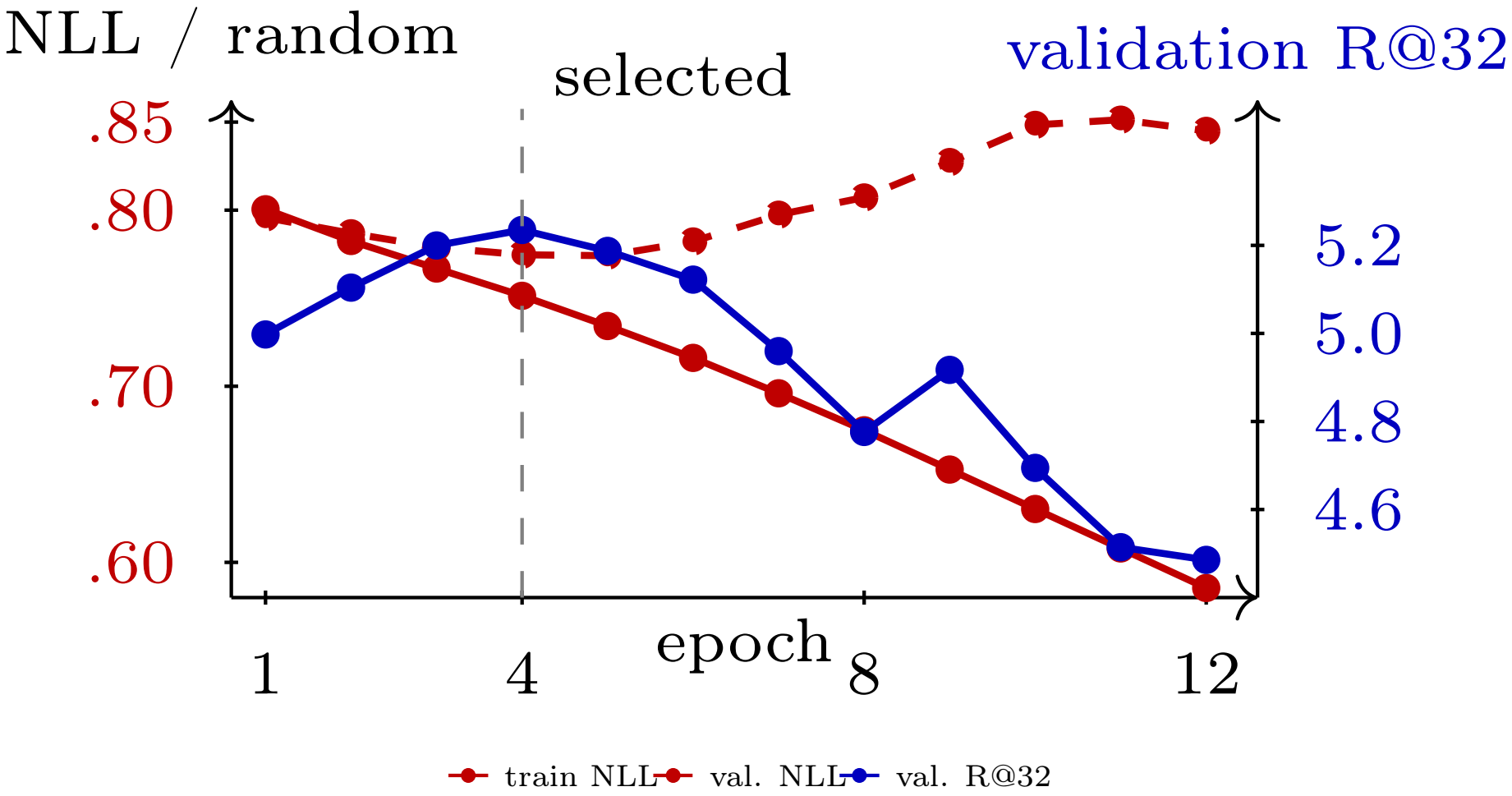
\begin{figure}[t]
  \centering
  \resizebox{0.76\linewidth}{!}{%
  \begin{tikzpicture}[x=0.34cm,y=0.35cm,font=\scriptsize]
    \draw[->] (0.6,0) -- (12.6,0);
    \node at (6.6,-0.55) {epoch};
    \draw[->] (0.6,0) -- (0.6,5.65) node[above] {NLL / random};
    \draw[->] (12.6,0) -- (12.6,5.65)
      node[above,text=blue!75!black] {validation R@32};
    \foreach \x in {1,4,8,12}
      \draw (\x,0.08) -- (\x,-0.08) node[below=2pt] {\x};
    \foreach \y/\lab in {0.4/.60,2.4/.70,4.4/.80,5.4/.85}
      \draw (0.68,\y) -- (0.52,\y) node[left=2pt,text=red!75!black] {\lab};
    \foreach \y/\lab in {1/4.6,2/4.8,3/5.0,4/5.2}
      \draw (12.52,\y) -- (12.68,\y) node[right=2pt,text=blue!75!black] {\lab};
    \draw[red!75!black,thick]
      plot[mark=*,mark size=1.2pt] coordinates {(1,4.410) (2,4.050) (3,3.737) (4,3.427)
        (5,3.084) (6,2.722) (7,2.320) (8,1.900) (9,1.454)
        (10,1.006) (11,0.558) (12,0.109)};
    \draw[red!75!black,dashed,thick]
      plot[mark=*,mark size=1.2pt] coordinates {(1,4.316) (2,4.137) (3,3.977) (4,3.893)
        (5,3.883) (6,4.044) (7,4.348) (8,4.544) (9,4.946)
        (10,5.368) (11,5.427) (12,5.300)};
    \draw[blue!75!black,thick]
      plot[mark=*,mark size=1.2pt] coordinates {(1,2.988) (2,3.520) (3,3.999) (4,4.175)
        (5,3.937) (6,3.611) (7,2.799) (8,1.881) (9,2.586)
        (10,1.473) (11,0.572) (12,0.428)};
    \draw[gray,dashed] (4,0) -- (4,5.55);
    \node[above right,align=left] at (4,5.35) {selected};
  \end{tikzpicture}}
  \begin{tikzpicture}[font=\scriptsize,baseline]
    \draw[red!75!black,thick] (0,0) -- (0.32,0)
      node[midway,circle,fill=red!75!black,inner sep=1.2pt] {}
      node[right,black] {train NLL};
    \draw[red!75!black,dashed,thick] (1.65,0) -- (1.97,0)
      node[midway,circle,fill=red!75!black,inner sep=1.2pt] {}
      node[right,black] {val. NLL};
    \draw[blue!75!black,thick] (3.15,0) -- (3.47,0)
      node[midway,circle,fill=blue!75!black,inner sep=1.2pt] {}
      node[right,black] {val. R@32};
  \end{tikzpicture}
  \caption{Loss--retrieval alignment for the 3.23M OneRec-1.7B verifier on
  validation.  NLL/random is mean set-marginal NLL divided by uniform-ranking NLL.}
  \label{fig:loss-recall-alignment}
\end{figure}

Figure~\ref{fig:loss-recall-alignment} shows R@32 peaking at epoch~4,
validation NLL bottoming at epoch~5, and both degrading thereafter while
training NLL keeps falling.  Across checkpoints, validation NLL correlates
with Recall@32 at $r=-0.943$.  Validation loss therefore tracks retrieval
quality within this run, though the one-epoch offset favors final checkpoint
selection on retrieval metrics.

\subsection{RQ4: Which supervision and negatives matter?}
\label{sec:supervision-controls}

Two choices distinguish NBV supervision from single-continuation NTP: treating
all annotated items as co-valid positives and training against the generator's
own high-scoring mistakes.  Table~\ref{tab:objective-controls} isolates both.  The
pairwise control enforces $H>\mathcal D$ and $A>\mathcal D$ with equal weight
on the two positive families, where $H$ is the position-1 target, $A$ contains
distinct targets at positions 2--10, and $\mathcal D$ contains generated
non-targets.  The single-positive control keeps
the same Beam pool and shared softmax denominator but retains only the position-1
target $H$ in the numerator.  It is substantially weaker than the multi-positive NBV
recipe: changing only the positive set improves R@32 by 0.399 points (8.3\%
relative) and Pass@32 by 3.073 points (12.0\% relative).
Although pairwise loss directly penalizes positive--negative inversions, its
test result is close to the set-marginal objective.  Main results use
set-marginal supervision because it directly optimizes the set-valued retrieval
probability in Eq.~\ref{eq:multi-positive}.  The catalog-random and in-batch controls
match the Beam negative count per example, exclude every target and history
PID, and recompute each sampled item's frozen autoregressive score.  Replacing
Beam negatives with either pool loses approximately 0.60 Recall and 3.45 Pass
points.  Generator-conditioned Beam negatives are therefore more effective
than either sampled pool.

\begin{table}[!h]
  \vspace{-0.35\baselineskip}
  \centering
  \footnotesize
  \setlength{\tabcolsep}{1.4pt}
  \caption{OneRec-1.7B Short Video Rec test controls with the same NBV architecture;
  values are three-seed means.}
  \label{tab:objective-controls}
  \begin{tabular}{llrr}
    \toprule
    Objective & Negatives & R@32 & Pass@32 \\
    \midrule
    Single positive & Beam & 4.778 & 25.603 \\
    Multi-pos. pairwise & Beam & 5.140 & 28.655 \\
    Multi-pos. set-mass & Catalog-random & 4.576 & 25.201 \\
    Multi-pos. set-mass & In-batch & 4.582 & 25.240 \\
    Multi-pos. set-mass & Beam & \textbf{5.177} & \textbf{28.676} \\
    \bottomrule
  \end{tabular}
  \parbox{0.98\columnwidth}{\scriptsize The pairwise row uses equal-weight
  $H>\mathcal D$ and $A>\mathcal D$ losses;
  Appendix~\ref{app:pair-loss} gives the exact loss.  Bold marks the highest
  mean in each metric column.}
  \vspace{-0.45\baselineskip}
\end{table}

\subsection{RQ5: Can structured supervision support richer retrieval objectives?}
\label{sec:action-alignment}

The set-marginal loss treats all relevant items as exchangeable, but some retrieval
objectives prefer one action family.  RQ5 tests whether pairwise relations can
express that preference while retaining positive-over-negative supervision.
A separate user-disjoint 80/10/10 split is constructed from the 156,245
eligible public split-0 examples: 124,997 for training, 15,624 for validation,
and 15,624 for the action-labeled test set.  Preference weights and checkpoints
are selected only on this validation split.

For action $a$, relevant items are
divided into preferred $P_a$ and other-relevant $O_a=P\setminus P_a$;
Eq.~\ref{eq:pair-loss} is applied to the relations
$P_a>O_a$, $P_a>\mathcal D$, and $O_a>\mathcal D$.  Let
$\delta_{X,Y}=\mathbf 1[|X|>0\wedge|Y|>0]$.  The per-example objective is
\begingroup
\setlength{\abovedisplayskip}{3pt}
\setlength{\belowdisplayskip}{3pt}
\begin{equation}
  \mathcal L_a=
  \frac{\lambda_a\delta_{P_a,O_a}\mathcal L_{P_a>O_a}
    +\delta_{P_a,\mathcal D}\mathcal L_{P_a>\mathcal D}
    +\delta_{O_a,\mathcal D}\mathcal L_{O_a>\mathcal D}}
  {\lambda_a\delta_{P_a,O_a}+\delta_{P_a,\mathcal D}
    +\delta_{O_a,\mathcal D}}.
  \label{eq:action-tier-loss}
\end{equation}
\endgroup
Rows with a zero denominator are omitted.  Validation selects
$\lambda_a$ independently for each action; all three reported objectives select
$\lambda_a=0.5$.

On the separate user-disjoint action split, Table~\ref{tab:openonerec-action-alignment}
compares the targeted objectives with action-agnostic controls trained on the
same fitting split, with the same architecture, optimizer, budget, and three
seeds.  Long-view preference improves its target Recall@32 over the stronger
matched control by only 0.029 percentage points; its paired-seed delta is
$0.02864\pm0.02795$ points (mean $\pm$ sample standard deviation).  This is a
narrow signal, not strong evidence of a general steering benefit.  Its overall
Recall@32 and Pass@32 decrease by 0.055 and 0.173 points relative to the matched
set-marginal control.  Like and Forward do not improve their target recalls over
their strongest matched action-agnostic controls.  Thus the relations express
an action preference, but selective improvement is supported only weakly for
Long view under this recipe.

\begin{table}[h]
  \centering
  \footnotesize
  \setlength{\tabcolsep}{2pt}
  \renewcommand{\arraystretch}{0.95}
  \caption{Action-family Recall@32 (\%) on the separate OneRec-1.7B Short Video Rec
  action-labeled test split.  Matched action-agnostic controls and targeted
  objectives all train on \texttt{action\_fit}, select on \texttt{action\_dev},
  and evaluate on \texttt{action\_test}.}
  \label{tab:openonerec-action-alignment}
  \begin{tabular}{@{}lrrrr@{}}
    \toprule
    Objective & Overall & Long view & Like & Forward \\
    \midrule
    Beam-512 NLL & 4.490 & 3.597 & 2.087 & 9.861 \\
    Matched pairwise & 5.111 & 4.194 & \textbf{2.684} & 11.554 \\
    Matched set-mass & \textbf{5.131} & 4.256 & 2.647 & \textbf{11.778} \\
    \midrule
    Long-view preference & 5.075 & \textbf{4.285} & 2.663 & 11.433 \\
    Like preference & 5.092 & 4.176 & 2.678 & 11.464 \\
    Forward preference & 5.068 & 4.117 & 2.580 & 11.506 \\
    \bottomrule
  \end{tabular}
  \parbox{0.98\columnwidth}{\scriptsize Learned rows are three-seed means.
  Matched pairwise uses $H>\mathcal D$ and $A>\mathcal D$; matched set-mass
  uses the multi-positive set-mass objective.  Controls trained on the original
  fitting panel are excluded because that panel overlaps the action test set.
  Bold marks the highest mean in each column, not statistical significance.
  Targeted rows use $\lambda_a=0.5$.  Follow is omitted (332/15,624 test histories).}
\end{table}

\subsection{RQ6: Can a SID-only MIR-style ranker replace the verifier?}
\label{sec:standalone-ranker}

The MIR-style control compares NBV with a SID-only ranker trained without
frozen generator likelihoods or hidden states.  This comparison varies both
the ranking architecture and access to frozen generator representations.
A standalone ranker $g_\psi$ uses the history SID triples and each
candidate's SID triple from the same examples as NBV.  Its history encoder,
candidate-to-history attention, and candidate self-attention follow
multi-level interaction reranking (MIR) \citep{xi2022mir};
Appendix~\ref{app:standalone-ranker} gives the equations and full capacity
sweep.  Table~\ref{tab:standalone-scaling} compares the parameter-matched
ranker, its best scaled variant, and NBV.

\begin{table}[h]
  \centering
  \footnotesize
  \setlength{\tabcolsep}{1.4pt}
  \caption{Standalone ranker versus NBV on OneRec-1.7B Short Video Rec test.
  Learned rows use seed 260912 and validation-selected checkpoints; bold marks
  the best retrieval quality, while parameters and FLOPs are descriptive.}
  \label{tab:standalone-scaling}
  \begin{tabular}{lrrrr}
    \toprule
    System & Params & GFLOPs & R@32 & Pass@32 \\
    \midrule
    Frozen NLL & 0 & 0 & 4.517 & 24.865 \\
    SID ranker, matched & 3.23M & 0.119 & 2.573 & 17.681 \\
    SID ranker, best & 57.75M & 9.682 & 3.072 & 20.255 \\
    NBV & 3.23M & 2.029 & \textbf{5.211} & \textbf{28.857} \\
    \bottomrule
  \end{tabular}
  \parbox{0.98\columnwidth}{\scriptsize Dense-matmul FLOPs per history at
  $N=512$ and $L=31$, counting one multiply--accumulate as two FLOPs;
  embedding lookup, normalization, activation, masking, sorting, and the shared
  frozen-generator pass are excluded.}
\end{table}

At matched parameter count, the SID-only ranker trails frozen NLL and NBV.
Scaling it to 57.75M parameters and 9.682 GFLOPs still leaves gaps of 2.139
Recall and 8.602 Pass points to NBV.  NBV itself adds 2.029 GFLOPs per history.
This is below 0.1\% of a conservative decoder weight-matmul proxy; the estimate
is analytic and does not replace end-to-end latency measurement.

\subsection{RQ7: Does NBV also work in other recommendation domains?}
\label{sec:yambda-other-domains}

The OpenOneRec tasks share one platform and SID construction.  Yambda-5B
\citep{ploshkin2025} tests a third domain, music recommendation, with
4.79B timestamped interactions
over a 7.72M-item catalog, substantially different from RecIF short-video and
ads retrieval.  A separate YaMBDa RQ-NTP+NBV stack is trained.  The fixed NBV
uses its $D_0$ checkpoint throughout; Daily NBV is incrementally updated on
$D_d$ for a fixed 100,000-user subset of $U_{\rm fit}$ before evaluation on
$D_{d+1}$.  The full fitting cohort contains 861,815 users; it is not the
per-day update population.

  \begin{center}
  \footnotesize
  \setlength{\tabcolsep}{1.5pt}
  \captionof{table}{YaMBDa $U_{\rm test}$ Recall@100 (\%) by day; three-decimal
  values appear in Appendix~\ref{tab:yambda-test-daily}.  Bold marks each
  column's highest value; ties are both bold.}
  \label{tab:yambda-rq7-r100}
  \begin{tabular}{@{}lrrrrrrrr@{}}
    \toprule
    System & $D_1$ & $D_2$ & $D_3$ & $D_4$ & $D_5$ & $D_6$ & $D_7$ & Mean \\
    \midrule
    RQ-NTP & 23.2 & 22.2 & 23.1 & 23.1 & 23.0 & 22.7 & 23.2 & 22.92 \\
    + Fixed & \textbf{25.0} & 23.9 & 24.9 & 24.8 & 24.7 & 24.4 & 24.6 & 24.61 \\
    + Daily & \textbf{25.0} & \textbf{24.5} & \textbf{25.4}
      & \textbf{25.4} & \textbf{25.1} & \textbf{25.1} & \textbf{25.1} & \textbf{25.08} \\
    \bottomrule
  \end{tabular}
\end{center}
In Table~\ref{tab:yambda-rq7-r100}, fixed NBV improves all seven days and raises
mean R@100 by 7.35\%.  Daily NBV gains 9.39\% over RQ-NTP and 1.90\% over fixed
NBV, tying fixed NBV on $D_1$ by construction and winning on every updated day
$D_2$--$D_7$.
Appendix~\ref{app:yambda-daily} gives the protocol and complete Recall@10/100 results.

\section{Related work}

\paragraph{Generative retrieval.}
TIGER introduced semantic-ID generation for recommendation, and OpenOneRec
scales it to pretrained language models \citep{rajput2023,openonerec2025}.
Related work updates the generator's ranking objective
\citep{tang2024gr2,mekonnen2025ddro,yang2026bear,yu2026apao,fu2026rankgr,
xie2026sage,zhang2026recast}, alter prefix expansion
\citep{yang2026rgd,han2026restoring}, or jointly score completed items
\citep{tikhonovich2026,lipkina2026,liu2026recochain}; recent RecIF systems add
behavioral modeling and beam-aware distillation
\citep{li2026seqllm,zhang2026smartgr}.  NBV instead freezes generation and search.

\paragraph{$N$-best reranking and verification.}
Sequence models use second-pass $N$-best scoring in speech recognition
\citep{xu2022rescorebert}, machine translation \citep{lee2021}, and math and
code generation \citep{cobbe2021verifiers,ni2023lever}.  NBV brings this
fixed-support verification pattern to grounded item retrieval.
Contemporaneous recommendation work ranks supplied SID slates through
generative reasoning \citep{tang2026rerankid} or adapts a generative ranker
with iterative latent residual reasoning \citep{shi2026refiner}.  NBV instead
keeps the first-stage generator fixed and trains a small residual scorer on its
realized, grounded candidate pool.

\paragraph{Multi-positive and listwise retrieval objectives.}
ListNet \citep{cao2007} learns query-level rankings by matching predicted and
target relevance distributions.  MIL-NCE \citep{miech2020milnce} aggregates
positive probability mass in a set-marginal contrastive objective to handle
noisy video--narration alignment, with evaluation on text--video retrieval.
CODER \citep{zerveas2022coder} uses retrieved query-specific candidates,
precomputed document embeddings, and a fully listwise ListNet-style KL loss,
including settings with multiple relevant documents per query.  These works
establish the broader multi-positive/listwise learning framework.  NBV applies
an existing set-marginal objective to the frozen generator's realized,
grounded SID item pool and analyzes its relationship to NTP; this is not a
claim to introduce generic multi-positive listwise learning.

\paragraph{Recommendation reranking and learning to rank.}
RankNet, LambdaMART, and ListNet establish pairwise and listwise objectives;
SetRank and MIR add cross-candidate context
\citep{burges2005,burges2010lambdamart,cao2007,
pang2020setrank,xi2022mir}.  A recent recommendation verifier
\citep{zhang2026verifiers} trains an autoregressive identifier likelihood from
one next-item continuation without pool negatives and uses reciprocal-rank
fusion.  NBV instead learns an additive item-level residual from the realized
grounded list, multi-positive labels, and in-pool hard negatives.
Its action relation connects to preference optimization \citep{chen2024sdpo},
and its frozen-model adaptation to side networks and residual energy models
\citep{zhang2020,bakhtin2021}.  Unlike reward-guided decoding, NBV cannot alter
beam support \citep{yang2026rgd}.

\section{Conclusion and Future Work}

NBV adds multi-positive item ranking to a frozen semantic-ID retriever while
preserving its decoder and base-score fallback.  Across four OpenOneRec
backbones it improves two tasks and separates search, SID-to-PID grounding,
and final-ordering failures.  A parameter-matched DIN control retains much of
the gain over likelihood ranking but trails NBV in 14 of 16 reported metrics.
Scorer-only B200 measurements also show that NBV has lower incremental latency
than DIN.  On YaMBDa-5B music retrieval, daily updates
improve mean R@100 by 9.39\% over RQ-NTP and outperform fixed NBV after every
update.

Future work can use NBV as a reward for on-policy generator post-training,
alternating candidate generation, preference optimization, and pool refresh
while preserving candidate diversity and avoiding reward exploitation
\citep{openonerec2025,tang2024gr2,mekonnen2025ddro,yang2026rgd,
zhang2026recast,xie2026sage}.

\section*{Impact Statement}

This work can improve the relevance of generative retrieval systems without
retraining their generators.  As with other recommender-system ranking methods,
serving may amplify popularity, exposure, or annotation biases.  Practical
use should therefore audit user- and creator-level exposure, feedback loops,
data, and false negatives in the relevance labels.

\FloatBarrier
\bibliographystyle{assets/plainnat}
\bibliography{main}

\clearpage
\beginappendix

\section{Additional derivations and controls}

\subsection{Proof of Proposition 1}
\label{app:ntp-reduction}

Under the proposition's assumptions, $\mathcal C$ and its grounding are fixed,
so
\begin{align}
  D_\theta(h)
  &=\sum_{j\in\mathcal C(h)}p_\theta(c(j)\mid h)\nonumber\\
  &=\sum_{s\in\mathcal S}n_h(s)p_\theta(s\mid h),
  \label{eq:ntp-reduction}
  \\
  n_h(s)&=\left|\{i\in\mathcal C(h):c(i)=s\}\right|.\nonumber
\end{align}
If $c$ is injective and $c(\mathcal C(h))=\mathcal S$, then $n_h(s)=1$ for
every $s$, so $D_\theta(h)=1$ and the singleton retrieval loss is exactly NTP.
Conversely, equality for every target and every strictly positive sequence
distribution requires $D_\theta(h)=1$ for every such distribution.  The linear
form in Eq.~\ref{eq:ntp-reduction} can be identically one on the probability
simplex only when $n_h(s)=1$ for every $s$.  Thus no SID can be missing
($n_h(s)=0$) or shared by multiple items ($n_h(s)>1$), proving surjectivity and
injectivity, respectively.

\subsection{Matched DIN control}
\label{app:din-control}

Let $q$ be the projected frozen state at the final query boundary, $e_i$ the
projected sum of candidate $i$'s frozen SID-token embeddings, and
$\bar s_{0,i}$ its candidate-pool-normalized base score.  The frozen generator
prompt supplies DIN's behavior sequence: we take
the states at the last $L=31$ \texttt{<|sid\_end|>} boundaries,
$H=(h_1,\ldots,h_L)$.  For each candidate--history pair, the feature-rich DIN
reported in Table~\ref{tab:openonerec-setmass} computes an unnormalized local
activation weight and pools
\begin{equation}
  \begin{aligned}
    u_{it}&=\operatorname{MLP}_{\rm act}
      ([e_i,h_t,e_i-h_t,e_i\odot h_t]),\\
    a_i&=\sum_{t=1}^{L}m_tu_{it}h_t,\\
    r_i^{\rm DIN}&=\operatorname{MLP}_{\rm out}
      ([q,e_i,a_i,e_i\odot a_i,\bar s_{0,i}]).
  \end{aligned}
  \label{eq:din-control}
\end{equation}
Here $m_t$ masks padding; the activation weights are not softmax-normalized.
Final ranking uses $s_0+r_i^{\rm DIN}$.

\subsection{Standalone MIR-style ranker}
\label{app:standalone-ranker}

The standalone ranker is trained from scratch from history and candidate SID
triples; it uses neither $s_0$ nor frozen-generator states.  It embeds history
and candidate SIDs with separate tables.
With $M=3$ SID positions and $T$ history items,
\begin{align}
  e_t^h&=\sum_{m=1}^{M}E_m^h[c_{t,m}]+p_t,\\
  e_i^c&=\sum_{m=1}^{M}E_m^c[c_{i,m}],\\
  H&=\operatorname{Enc}_\psi(e_{1:T}^h),
  \qquad z_i^{(0)}=W_c e_i^c.
  \label{eq:standalone-inputs}
\end{align}
Each candidate maintains a fixed-size relevance state $z_i^{(\ell)}$.  A
shared layer first retrieves candidate-conditioned history evidence and then
exchanges evidence among candidates:
\begin{align}
  r_i^{(\ell)}
    &=\operatorname{CrossAttn}\!\left(
      \operatorname{LN}(z_i^{(\ell)}),H,H\right),\\
  \widetilde z_i^{(\ell)}&=z_i^{(\ell)}+r_i^{(\ell)},\\
  a_i^{(\ell)}
    &=\operatorname{SelfAttn}_i\!\left(
      \operatorname{LN}(\widetilde Z^{(\ell)})\right),\\
  u_i^{(\ell)}
    &=\widetilde z_i^{(\ell)}+a_i^{(\ell)},\\
  z_i^{(\ell+1)}
    &=u_i^{(\ell)}+\operatorname{FFN}\!\left(
      \operatorname{LN}(u_i^{(\ell)})\right).
  \label{eq:standalone-layer}
\end{align}
This follows MIR's candidate--history and candidate--candidate interaction
structure \citep{xi2022mir}.  No candidate-position embedding is used, so the
candidate self-attention is permutation equivariant.  The output and training
loss are
\begin{align}
  v_i&=\operatorname{GELU}\!\left(
      W_1\operatorname{LN}(z_i^{(D_r)})+b_1\right),\\
  g_i&=g_\psi(i\mid h,\mathcal C)
      =e^\tau w_2^\top v_i+b_2,\\
  Z_g&=\sum_{j\in\mathcal C}e^{g_j},\\
  \mathcal L_{\rm standalone}
    &=-\log\!\left(\frac{\sum_{p\in P\cap\mathcal C}e^{g_p}}{Z_g}\right).
  \label{eq:standalone-loss}
\end{align}
Here $\tau$ is a learned scalar logit scale initialized to zero, so
$e^\tau=1$ at initialization, and $D_r$ is the ranker's number of interaction
blocks; all reported standalone experiments use $D_r=1$.  Rows with
$P\cap\mathcal C=\varnothing$ contribute zero training loss
and remain misses in evaluation.

Table~\ref{tab:standalone-full-scaling} gives the complete single-seed
capacity sweep used by RQ6.

\begin{table}[h]
  \centering
  \footnotesize
  \setlength{\tabcolsep}{1.2pt}
  \caption{Full MIR-style standalone-ranker sweep on OneRec-1.7B Short Video
  Rec test.  FLOPs follow the convention in Table~\ref{tab:standalone-scaling};
  bold marks the highest retrieval quality.}
  \label{tab:standalone-full-scaling}
  \begin{tabular}{rrrrrr}
    \toprule
    $d$ & $D_r$ & Params & GFLOPs & R@32 & Pass@32 \\
    \midrule
    64 & 1 & 3.23M & 0.119 & 2.573 & 17.681 \\
    288 & 1 & 16.04M & 1.382 & 2.835 & 19.161 \\
    564 & 1 & 33.68M & 4.038 & 2.954 & 19.440 \\
    864 & 1 & 57.75M & 9.682 & \textbf{3.072} & \textbf{20.255} \\
    1,408 & 1 & 111.42M & 25.639 & 3.035 & 19.855 \\
    \bottomrule
  \end{tabular}
\end{table}

\subsection{Balanced pairwise ranking loss}
\label{app:pair-loss}

For nonempty item sets $X,Y\subseteq\mathcal C(h)$, define
$\Delta_{xy}=s_{\mathrm{NBV}}(y\mid h,\mathcal C)
-s_{\mathrm{NBV}}(x\mid h,\mathcal C)$.  The balanced
pairwise logistic loss is
\begin{equation}
  \mathcal L_{X>Y}=\frac{1}{|X||Y|}
  \sum_{x\in X}\sum_{y\in Y}\log\!\left(1+e^{\Delta_{xy}}\right).
  \label{eq:pair-loss}
\end{equation}
Each summand divided by $\log 2$ upper-bounds that pair's inversion indicator;
therefore $\mathcal L_{X>Y}/\log 2$ upper-bounds the average inversion rate.

\paragraph{NBV capacity.}
\label{app:capacity-scaling}
Across a 48-fold parameter range, Recall@32 and Pass@32 vary by only 0.041 and
0.307 points between 1.21M and 57.75M parameters.  Each configuration uses one
seed and a size-specific learning rate and stopping epoch; no capacity trend is
resolved under these recipes.

\FloatBarrier
\subsection{Daily adaptation on Yambda-5B}
\label{app:yambda-daily}

\begin{table*}[!b]
  \centering
  \footnotesize
  \setlength{\tabcolsep}{3.8pt}
  \renewcommand{\arraystretch}{0.82}
  \caption{Held-out $U_{\rm test}$ Recall (\%) by day.  Bold marks each
  panel-column's highest value; ties are both bold.}
  \label{tab:yambda-test-daily}
  \begin{tabular}{@{}lrrrrrrrr@{}}
    \toprule
    System & $D_1$ & $D_2$ & $D_3$ & $D_4$ & $D_5$ & $D_6$ & $D_7$ & Mean \\
    \midrule
    \multicolumn{9}{l}{\textbf{A. Recall@10}} \\
    RQ-NTP & 9.325 & 9.429 & 9.516 & 9.339 & 9.652 & 9.574 & 9.390 & 9.461 \\
    RQ-NTP + NBV & \textbf{10.459} & 10.359 & 10.561 & 10.340 & 10.633 & 10.661 & 10.437 & 10.493 \\
    RQ-NTP + Daily NBV & \textbf{10.459} & \textbf{10.696} & \textbf{10.925}
      & \textbf{11.117} & \textbf{11.091} & \textbf{11.038} & \textbf{11.119} & \textbf{10.921} \\
    \addlinespace
    \multicolumn{9}{l}{\textbf{B. Recall@100}} \\
    RQ-NTP & 23.153 & 22.188 & 23.109 & 23.133 & 23.017 & 22.684 & 23.190 & 22.925 \\
    RQ-NTP + NBV & \textbf{24.953} & 23.938 & 24.873 & 24.843 & 24.694 & 24.401 & 24.565 & 24.609 \\
    RQ-NTP + Daily NBV & \textbf{24.953} & \textbf{24.499} & \textbf{25.369}
      & \textbf{25.415} & \textbf{25.081} & \textbf{25.101} & \textbf{25.121} & \textbf{25.077} \\
    \bottomrule
  \end{tabular}
  \parbox{0.96\textwidth}{\scriptsize Metrics use users with a nonempty daily
  target.  RQ-NTP+NBV always uses D0.  Daily NBV also uses D0 on $D_1$, then the
  checkpoint updated through $D_{d-1}$ on $D_d$.}
\end{table*}

\begin{figure*}[t]
  \centering
  \resizebox{0.76\textwidth}{!}{%
  \begin{tikzpicture}[font=\scriptsize,
    rowlabel/.style={align=right,font=\scriptsize\bfseries},
    cell/.style={draw=black!30,rounded corners=0.8mm,minimum height=8mm,align=center},
    train/.style={cell,fill=blue!10,draw=blue!55!black},
    dev/.style={cell,fill=orange!10,draw=orange!65!black},
    test/.style={cell,fill=green!9,draw=green!50!black},
    unused/.style={cell,fill=black!3,text=black!45}]
    \foreach \x/\day in {3.50/D0,4.85/D1,6.20/D2,7.55/D3,
                          8.90/D4,10.25/D5,11.60/D6,12.95/D7}
      \node[font=\scriptsize\bfseries] at (\x,3.22) {\day};
    \node[rowlabel] at (2.35,2.40) {$U_{\rm fit}$\\861,815};
    \node[rowlabel] at (2.35,1.20) {$U_{\rm dev}$\\20,947};
    \node[rowlabel] at (2.35,0.00) {$U_{\rm test}$\\9,208};

    \node[train,minimum width=13.5mm] at (3.50,2.40) {D0 NBV};
    \node[train,minimum width=81mm] at (8.225,2.40)
      {Daily updates on $D_1$--$D_6$ (fixed 100k users; one pass/day)};
    \node[unused,minimum width=13.5mm] at (12.95,2.40) {--};

    \node[unused,minimum width=27mm] at (4.175,1.20) {--};
    \node[dev,minimum width=81mm] at (9.575,1.20)
      {Protocol development on $D_2$--$D_7$; no daily retuning};

    \node[unused,minimum width=13.5mm] at (3.50,0.00) {--};
    \node[test,minimum width=94.5mm] at (8.90,0.00)
      {One-shot final reporting on $D_1$--$D_7$};
  \end{tikzpicture}}
  \caption{YaMBDa user-by-day split.  An update on a fixed 100,000-user subset
  of $U_{\rm fit}$ in $D_d$ precedes evaluation at $T_{d+1}$.  The full fitting
  cohort contains 861,815 users; 524,288 is the D0 rows-per-epoch budget, not
  its user count.  The protocol is fixed on the development cohort before
  $U_{\rm test}$ is evaluated.}
  \label{fig:yambda-split}
\end{figure*}
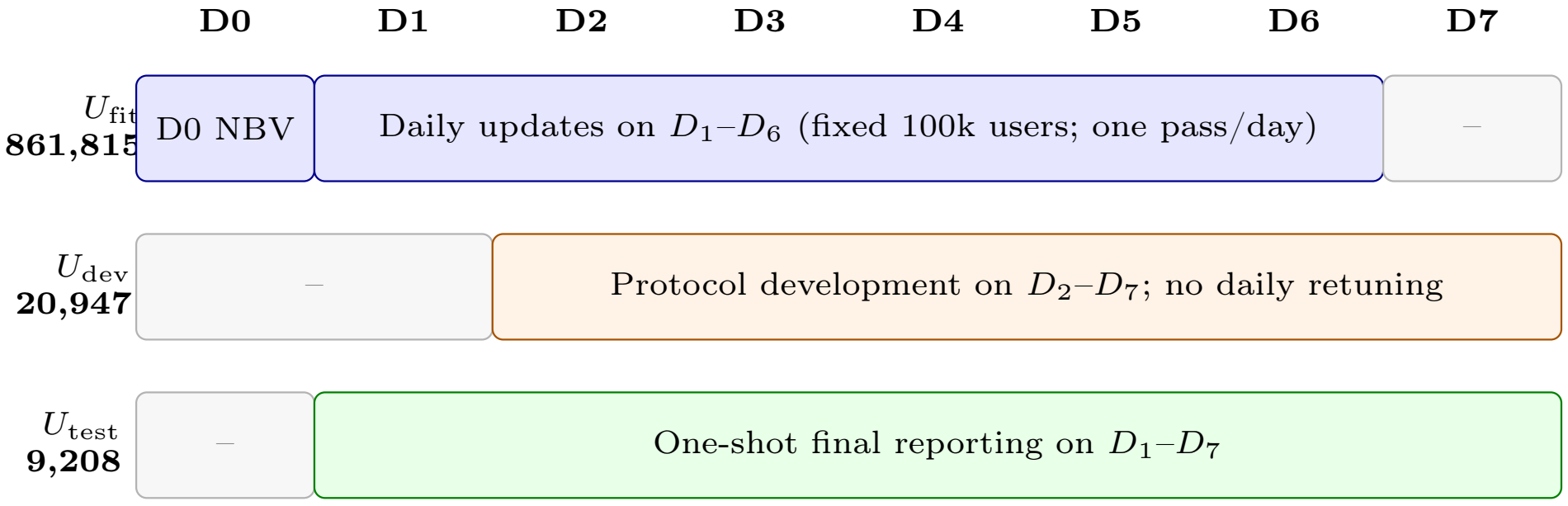

Yambda-5B \citep{ploshkin2025} contains 4.79B timestamped music interactions
over 7.72M items.  User-disjoint fit, development, and test cohorts are crossed
with 24-hour slices $D_d=[T_d,T_{d+1})$; histories stop at $T_d$ and labels
come from $D_d$ (Figure~\ref{fig:yambda-split}).  Daily targets are the distinct
Listen+ items in that complete 24-hour slice.  Recall is macro-averaged over
users with a nonempty daily target, retaining candidate-generation misses;
empty-target users are excluded.  Reported day means are the unweighted
arithmetic mean of the seven daily metrics, not a pooled user-day estimate.

\paragraph{NBV for RQ-NTP.}
Frozen RQ-NTP supplies a Beam-1024 candidate pool and base score $s_0$.
The 117.3M-parameter YaMBDa NBV consumes four RQ-code embeddings plus one
collision-ordinal embedding, the last 31 history states, and eight fixed
retrieval features.  Four width-1,280 blocks
combine candidate self-attention, history cross-attention, and 5,120-wide FFNs;
final ranking uses $s_0+r_\phi$.

\paragraph{Three positive views.}
D0 training treats three sources as co-valid: the immediate hard-next item,
distinct Listen+ items in the following 24 hours, and the next-new item---the
first future Listen+ item absent from the visible prefix.  The next-new view
adds a discovery signal amid frequent repeated listens.  Their deduplicated
in-beam union uses Eq.~\ref{eq:multi-positive} on the eligible-candidate subset
$\mathcal C_{\rm elig}(h)\subseteq\mathcal C(h)$: unknown or censored candidates
are masked out of the D0 softmax denominator rather than treated as negatives.
The numerator uses positives intersected with that same eligible subset;
rows without an eligible in-beam positive have zero loss.  Daily updates use
complete 24-hour target windows and \texttt{unknown\_policy=none}, so no
additional unknown-candidate censoring is applied.

\paragraph{Daily updating.}
Before $D_1$, a disjoint $U_{\rm fit}$ calibration subset selects the D0
checkpoint and a fixed 100,000-user subset defines the daily-update stream.
For $d=1,\ldots,6$, Daily NBV makes one pass over that subset in $D_d$ before
evaluation on $D_{d+1}$, without hyperparameter retuning.  Static NBV always
uses D0; Daily NBV is cumulative, and the two rows are identical on $D_1$.

Table~\ref{tab:yambda-test-daily} reports both retrieval cutoffs for the frozen
and cumulatively updated systems.  Mean R@10 rises from 9.461 for RQ-NTP to
10.493 with fixed NBV (+10.9\%) and 10.921 with Daily NBV (+15.4\%).  Daily NBV
ties fixed NBV on $D_1$ and wins every $D_2$--$D_7$ cell at both cutoffs.

\subsection{NBV on RecIF implementation details}
\label{app:implementation}

Each example has at most 512 PIDs with three SID codes, route log-probability,
and a validity mask.  The final query and 31 right-aligned item-boundary states
have frozen width $d_0=2048$ (1.7B) or 4096 (8B).  Candidate SID sums, query,
and history project to 256; two pre-norm four-head cross-attention blocks use
1024-wide GELU FFNs.  A zero-initialized LayerNorm--MLP head
$(257\!\rightarrow\!256\!\rightarrow\!1)$ gives 3.23M/4.82M trainable
parameters; dropout, candidate self-attention, and generator updates are absent.

Three-token Beam-512 routes are likelihood-ordered, popularity-expanded,
deduplicated, and capped at 512 PIDs.  Targets are positives and other valid
candidates are hard negatives; rows lacking either class have zero loss.
Five AdamW epochs use batch 64, $\mathrm{lr}=10^{-4}$, $\mathrm{wd}=0.01$,
bf16, and clip 1.0.  Validation selects each of three seeds by R@32, then
Pass@32 and R@10; tables report their mean.

\end{document}

%% file: arxiv_metadata.tex
\author[1]{Benyu Zhang}
\author[1]{Qiang Zhang}
\author[1]{Huiying Li}
\author[1]{Yanli Liu}
\author[1]{Qifei Wang}
\author[1]{Yao Zhang}
\author[1]{Hongbo Zhang}
\author[1]{Shen Li}
\author[1]{Shakhzod Ali-Zade}
\author[1]{Gedi Zhou}
\author[1]{Qunshu Zhang}
\affiliation[1]{Meta}